# Digital holography-assisted differential phase contrast microscopy for full-spectrum phase reconstruction

Hu Liu [a,b], Jialin Liu [b,c,*], Linbo Wang [b], Yao Tan [b], Wei Zhou [b], Xibin Yang [b,c,d,e,*]

[a] *School of Physics and Electronic Information, Huaiyin Normal University, Huai’an 223300, China*
[b] *Suzhou Institute of Biomedical Engineering and Technology, Chinese Academy of Sciences, Suzhou, Jiangsu 215163, China*
[c] *Jinan Guoke Medical Technology Development Co., Ltd, Jinan 250101, China*
[d] *State Key Laboratory of Digestive Health, Beijing, China*
[e] *Jiangsu Key Laboratory for Advanced Theranostics and Medical Instrumentation, Suzhou, Jiangsu 215163, China*

**Abstract**

Differential phase contrast (DPC) microscopy offers high-resolution quantitative phase imaging under partially coherent illumination. However, its phase response is weak at low spatial frequencies and vanishes over a finite frequency range when the illumination numerical aperture (NA) is smaller than the objective NA. This limited low-frequency phase transfer leads to phase underestimation and compromises quantitative accuracy. Here, we propose digital holography-assisted differential phase contrast (DH-DPC) microscopy to improve low-frequency phase recovery while preserving the high spatial resolution of DPC. Digital holography supplies low-frequency phase information relative to an optical reference, while DPC provides high-frequency structural information. The method requires only four image acquisitions in a shared optical system, comprising one off-axis hologram and three intensity images acquired under asymmetric illumination. The phase maps are reconstructed independently and then combined through complementary spectral weighting. Experiments on a quantitative phase resolution target demonstrate that DH-DPC improves low-frequency phase recovery, even under unmatched illumination, while retaining the high-frequency information provided by DPC. DH-DPC resolves a line-pair period of 0.691 μm, compared with 1.381 μm for digital holography alone. Imaging of *Paramecium* further demonstrates the simultaneous recovery of overall morphology and fine structural details. DH-DPC provides a practical approach to quantitative phase imaging that combines improved phase fidelity with the high spatial resolution of DPC.

## 1. Introduction

Quantitative phase imaging (QPI) enables label-free characterization of transparent specimens by measuring their optical path length distributions, with widespread applications in biomedical imaging and optical metrology [1–4]. Accurate quantitative characterization requires the faithful recovery of both slowly varying phase distributions and fine structural details, which are encoded at different spatial frequencies. Among existing QPI techniques, differential phase contrast (DPC) microscopy is particularly attractive owing to its extended spatial bandwidth, straightforward optical implementation, and efficient phase reconstruction [5–7]. However, its quantitative accuracy remains strongly dependent on the frequency response of the imaging system [8].

To improve the quantitative performance of DPC, extensive research has focused on optimizing its phase transfer function (PTF) through illumination design and enhancing reconstruction stability through noise correction [9–13]. Despite these advances, DPC is intrinsically insensitive to a spatially uniform phase shift. From a spatial-frequency perspective, the phase response of DPC is governed by the difference between two oppositely shifted pupil functions integrated over the illumination distribution [5,9]. At low spatial frequencies, the two shifted pupils largely overlap, resulting in substantial cancellation of their contributions to phase contrast. Consequently, this weak response compromises the accuracy of low-frequency phase recovery even under matched illumination. When the illumination numerical aperture (NA) is smaller than the objective NA, this cancellation becomes complete over a finite range of low spatial frequencies, preventing the corresponding phase information from being transferred to the intensity images [5,15]. As a result, DPC resolves fine structural details while substantially underestimating the phase delay within large structures, revealing a discrepancy between spatial resolution and quantitative phase accuracy.

The intrinsic limitations of low-frequency phase transfer have motivated the development of complementary phase measurement strategies [14]. Although illumination optimization and computational reconstruction can improve the recovery of weakly encoded phase information, they cannot uniquely recover information absent from the acquired measurements. Transport-of-intensity differential phase contrast (TI-DPC) incorporates defocus-based phase information to compensate for the deficient low-frequency response of DPC [15]. Similarly, transport-of-intensity equation (TIE)-assisted Fourier ptychographic microscopy (FPM) improves phase recovery across spatial frequencies [16]. However, the accuracy of TIE-based phase retrieval depends on the appropriate selection of the defocus distance and the boundary conditions imposed during phase reconstruction [17,18]. As an alternative to defocus-based phase retrieval [19–22], digital holography (DH) has recently been integrated with FPM in Fourier holo-ptychographic microscopy (FHPM), enabling accurate low-frequency phase recovery and extended spatial bandwidth [23]. Nevertheless, the acquisition of multiple angularly diverse intensity images and the associated iterative reconstruction introduce additional acquisition and computational overhead [24–27].

* Corresponding authors
*E-mail address*: liujl@sibet.ac.cn (J. Liu), yangxb@sibet.ac.cn (X. Yang).

The complementary phase transfer characteristics of DH and DPC offer an alternative route to full-spectrum phase reconstruction. By measuring the specimen-induced phase shift relative to an optical reference wave [28,29], off-axis DH provides independent low-frequency phase information and a reference-defined phase offset without requiring axial intensity diversity. Nevertheless, its coherent spatial bandwidth and holographic spectral filtering restrict the recovery of fine structural details [30,31]. These characteristics are complementary to those of DPC, which offers extended spatial bandwidth but deficient low-frequency phase transfer. Exploiting this intrinsic complementarity provides a physical basis for accurate low-frequency phase recovery while preserving the high spatial resolution of DPC.

Building upon the complementary phase transfer characteristics of DH and DPC, we propose digital holography-assisted differential phase contrast (DH-DPC) microscopy for full-spectrum phase reconstruction. Through a unified analysis of their phase transfer characteristics, a complementary spectral weighting strategy is developed to integrate the independently reconstructed phase distributions. The proposed method is implemented in a shared optical system requiring only one off-axis hologram and three asymmetric illumination intensity images, thereby reducing acquisition requirements while avoiding iterative spectral synthesis. Experiments on a quantitative phase resolution target and *Paramecium* demonstrate improved low-frequency phase recovery while preserving the high spatial resolution of DPC. Furthermore, the proposed method alleviates low-frequency phase loss under unmatched illumination. DH-DPC thus provides an acquisition-efficient and computationally efficient approach to high-fidelity quantitative phase imaging across the accessible spatial-frequency spectrum.

## 2. Theory and method

### *2.1. Spatial-frequency response of DPC*

DPC encodes specimen phase into intensity variations through asymmetric partially coherent illumination. Following the weak object model of DPC [5], a thin specimen is described by its complex transmission $o(\mathbf{r}) = \exp[-\mu(\mathbf{r}) + i\phi(\mathbf{r})]$, where $\mu$ and $\phi$ denote absorption and phase at the measurement wavelength, respectively, and $\mathbf{r} = (x, y)$ is the transverse spatial coordinate. For weak absorption and phase variations,

$$o(\mathbf{r}) \simeq 1 - \mu(\mathbf{r}) + i\phi(\mathbf{r}). \tag{1}$$

Neglecting second-order object terms, the intensity spectrum under partially coherent illumination is

$$\tilde{I}(\mathbf{u}) = B\delta(\mathbf{u}) + H_{\mathrm{abs}}(\mathbf{u})\tilde{\mu}(\mathbf{u}) + H_{\mathrm{ph}}(\mathbf{u})\Phi(\mathbf{u}), \tag{2}$$

where $\delta$ is the Dirac delta function, $B$ is the background term, $\mathbf{u} = (u_x, u_y)$ is the spatial-frequency coordinate, $\Phi$ is the phase spectrum, $\sim$ denotes the Fourier transform, and $H_{\mathrm{abs}}$ and $H_{\mathrm{ph}}$ are the absorption transfer function and phase transfer function, respectively. For the in-focus, aberration-free system considered here, the objective pupil $P$ is real and symmetric. The background intensity and PTF are then determined by the source distribution $S$ and pupil $P$:

$$B = \iint S(\mathbf{u}') \left| P(\mathbf{u}') \right|^2 d^2\mathbf{u}', \tag{3}$$

$$H_{\mathrm{ph}}(\mathbf{u}) = i \iint S(\mathbf{u}') P^{*}(\mathbf{u}') [P(\mathbf{u}' + \mathbf{u}) - P(\mathbf{u}' - \mathbf{u})] d^2\mathbf{u}'. \tag{4}$$

Here, the * denotes complex conjugation, and $\mathbf{u}'$ specifies the illumination position in frequency space. Eq.(4) describes the phase contrast arising from the unequal overlap of the illumination with oppositely shifted pupils.

The DPC image is calculated as the normalized difference between images corresponding to complementary illumination patterns. Its Fourier spectrum is then modeled as:

$$I_j^{\mathrm{DPC}}(\mathbf{r}) = \frac{I_{j,+}(\mathbf{r}) - I_{j,-}(\mathbf{r})}{I_{j,+}(\mathbf{r}) + I_{j,-}(\mathbf{r})}, \qquad \tilde{I}_j^{\mathrm{DPC}}(\mathbf{u}) = T_j(\mathbf{u})\Phi(\mathbf{u}). \tag{5}$$

Here, $T_j = H_{\mathrm{ph},j,+} - H_{\mathrm{ph},j,-} / B_{j,+} + B_{j,-}$ is the normalized DPC PTF corresponding to the $j$ th illumination axis.. Combining two orthogonal differential measurements gives the Tikhonov reconstruction [5]:

$$\phi_{\mathrm{DPC}}(\mathbf{r}) = \mathcal{F}^{-1} \left\{ \frac{\sum_j T_j^{*}(\mathbf{u}) \tilde{I}_j^{\mathrm{DPC}}(\mathbf{u})}{\sum_j \left| T_j(\mathbf{u}) \right|^2 + \alpha} \right\}, \tag{6}$$

where $\alpha$ is the regularization parameter, $\mathcal{F}^{-1}$ denotes the inverse Fourier transform. The combined DPC PTF magnitude is $\left( \sum_j \left| T_j(\mathbf{u}) \right|^2 \right)^{1/2}$. With the illumination NA matched to the objective NA, DPC provides a phase response extending toward the partially coherent cutoff [32]. However, its weak low-frequency response makes the recovery of slowly varying phase distributions sensitive to noise and regularization [9]. When the illumination NA is smaller than the objective NA, a low-frequency gap appears in the DPC phase transfer function, preventing recovery of the corresponding phase information [5,15].

These limitations motivate a complementary measurement that improves low-frequency phase recovery while preserving the fine structural details resolved by DPC.

### *2.2. Holographic recovery of low-frequency phase*

DHM provides complementary low-frequency phase information by measuring the object field relative to a reference wave. In off-axis DHM, a tilted reference separates the interference cross terms in Fourier space, allowing the complex field to be recovered by filtering an isolated sideband [33,34]. After reference normalization and correction of the instrumental wavefront [35], the recovered field under plane-wave illumination can be expressed, using the same weak-object approximation as for DPC, as

$$U_{\mathrm{DHM}}(\mathbf{r}) = h_{\mathrm{DHM}} * o(\mathbf{r}) \approx 1 - h_{\mathrm{DHM}} * \mu + i h_{\mathrm{DHM}} * \phi, \tag{7}$$

where $*$ denotes convolution, and $h_{\mathrm{DHM}} = \mathcal{F}^{-1}\{P_{\mathrm{DHM}}\}$ is the coherent impulse response. The holographic phase is obtained as $\phi_{\mathrm{DHM}} = \mathrm{unwrap}\left[\arg\left(U_{\mathrm{DHM}}\right)\right]$. For the in-focus, real and symmetric pupil considered here, $h_{\mathrm{DHM}}$ is real. Since the normalized field in Eq.(7) is close to unity, its phase is approximately given by the imaginary term:

$$\phi_{\mathrm{DHM}} = \mathrm{unwrap}\left[\arg\left(U_{\mathrm{DHM}}\right)\right] \approx h_{\mathrm{DHM}} * \phi. \tag{8}$$

Taking the Fourier transform yields

$$\Phi_{\mathrm{DHM}}(\mathbf{u}) \approx T_{\mathrm{DHM}}(\mathbf{u})\Phi(\mathbf{u}), \qquad T_{\mathrm{DHM}}(\mathbf{u}) = P_{\mathrm{DHM}}(\mathbf{u}). \tag{9}$$

Here, $T_{\mathrm{DHM}}$ denotes the DHM PTF, relating the specimen phase spectrum to the reconstructed holographic phase spectrum under the weak-object approximation.

### *2.3. Complementary frequency-domain fusion*

The independently reconstructed DHM and DPC phase maps are first spatially registered and resampled onto a common object-plane grid. The DHM illumination wavelength is selected as the reference wavelength. Assuming negligible specimen dispersion between the two illumination wavelengths, the registered DPC phase map is converted to this reference as

$$\phi_{\mathrm{DPC}}(\mathbf{r}) = \frac{\lambda_{\mathrm{DPC}}}{\lambda_{\mathrm{DHM}}} \phi_{\mathrm{DPC}}^{\mathrm{rec}}(\mathbf{r}), \tag{10}$$

where $\phi_{\mathrm{DPC}}^{\mathrm{rec}}$ denotes the registered DPC phase reconstructed at $\lambda_{\mathrm{DPC}}$. Hereafter, $\phi_{\mathrm{DHM}}$ denotes the registered DHM phase map, and $\phi_{\mathrm{DPC}}$ denotes the wavelength-corrected DPC phase map. Their Fourier spectra are denoted by $\Phi_{\mathrm{DHM}}$ and $\Phi_{\mathrm{DPC}}$, respectively.

Following the spectral weighting strategy for complementary phase measurements [36], low-pass and high-pass weights combine the low-frequency phase information from DHM with the higher-frequency information from DPC. A smooth transition is introduced within a shared frequency range where both methods provide reliable phase information. The DHM weight is defined as

$$W_{\mathrm{DHM}}(u) = \begin{cases} 1, & u \le u_0 - \dfrac{L}{2}, \\ \dfrac{1}{2}\left[1 + \cos\left(\dfrac{\pi}{L}\left(u - u_0 + \dfrac{L}{2}\right)\right)\right], & \left|u - u_0\right| < \dfrac{L}{2}, \\ 0, & u \ge u_0 + \dfrac{L}{2}, \end{cases} \tag{11}$$

where $u = |\mathbf{u}|$, $u_0$ is the midpoint of the transition band, and $L > 0$ is its width, with $u_0 \ge L/2$. The complementary DPC weight is $W_{\mathrm{DPC}}(u) = 1 - W_{\mathrm{DHM}}(u)$. The fused spectrum and phase are then obtained as

$$\begin{gathered} \Phi_{\mathrm{fused}}(\mathbf{u}) = W_{\mathrm{DHM}}(u)\Phi_{\mathrm{DHM}}(\mathbf{u}) + W_{\mathrm{DPC}}(u)\Phi_{\mathrm{DPC}}(\mathbf{u}), \\ \phi_{\mathrm{fused}}(\mathbf{r}) = \mathcal{F}^{-1}\left\{\Phi_{\mathrm{fused}}(\mathbf{u})\right\}. \end{gathered} \tag{12}$$

At low spatial frequencies, the fused reconstruction retains the slowly varying phase distributions measured by DHM. At higher spatial frequencies, DPC contributes fine structural information within its extended bandwidth. The complementary weights provide a continuous transition between these contributions.

The complementary frequency coverage of DHM and DPC can be illustrated by a weighted combination of their PTF magnitudes. The DHM PTF and the DPC PTFs corresponding to the two orthogonal illumination axes are weighted by $W_{\mathrm{DHM}}$ and $W_{\mathrm{DPC}}$, respectively. The weighted combined PTF magnitude is defined as.

$$|T_{\mathrm{DH\text{-}DPC}}^{\mathrm{eq}}(\mathbf{u})| = \sqrt{W_{\mathrm{DHM}}^2(\mathbf{u})\left|T_{\mathrm{DHM}}(\mathbf{u})\right|^2 + W_{\mathrm{DPC}}^2(\mathbf{u})\sum\nolimits_j \left|T_j(\mathbf{u})\right|^2}. \tag{13}$$

The squared weights arise from squaring the weighted PTF magnitudes before summation. Eq.(12) defines the fusion of the reconstructed phase spectra, while Eq. (13) illustrates the complementary frequency coverage through the weighted PTF magnitudes..

Figure 1 illustrates the frequency complementarity of DHM and DPC using the USAF target. DPC resolves fine features but underestimates the phase values within larger target structures. DHM better preserves these phase levels, although its narrower spatial-frequency bandwidth limits the resolution of fine features. The fused reconstruction combines low-frequency phase information from DHM with higher-frequency structural information from DPC. The DHM PTF magnitude, the combined DPC PTF magnitude, and their weighted combination illustrate the complementary frequency coverage supporting the spectral fusion.

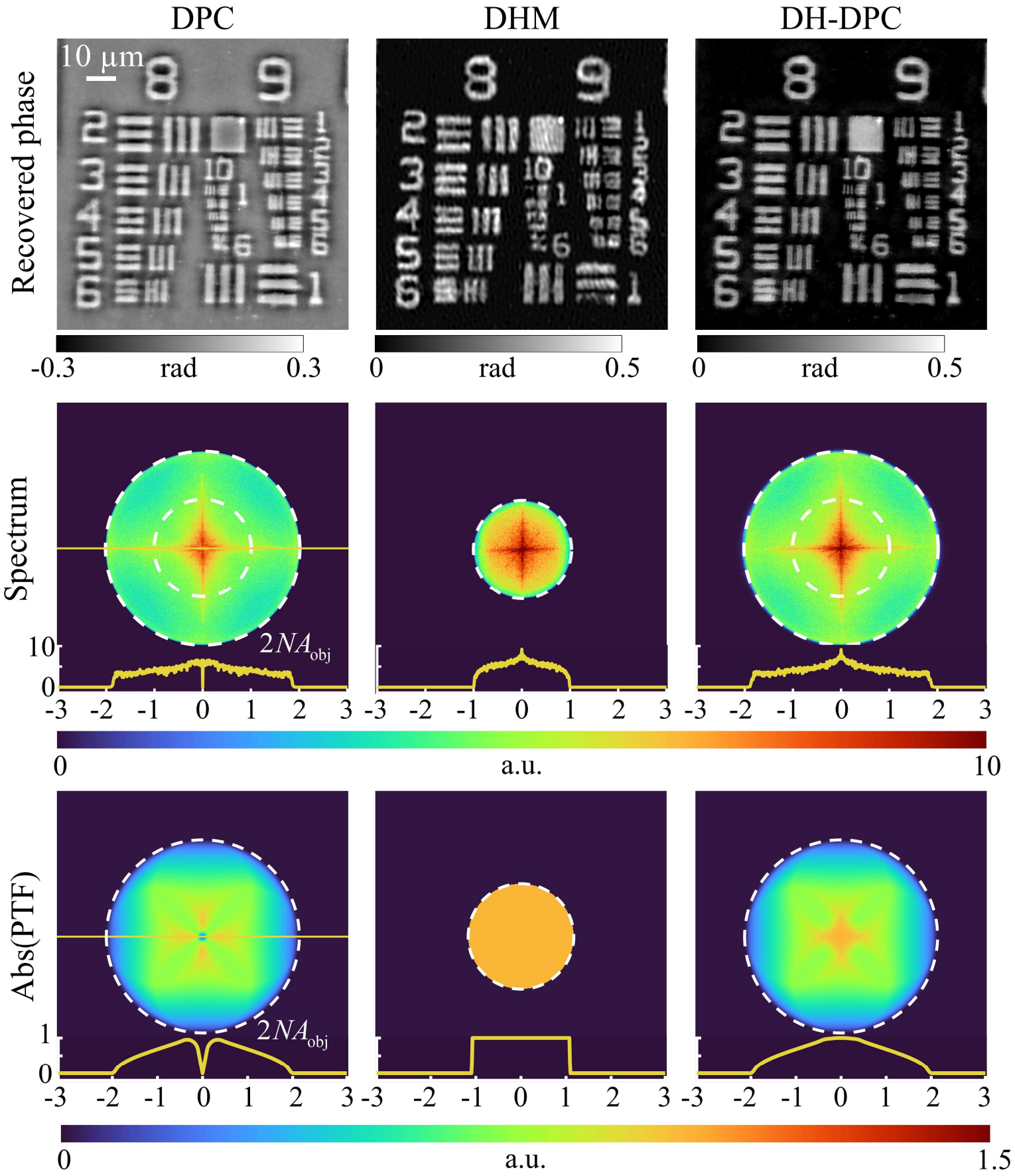

**Fig. 1.** Phase reconstruction and spatial-frequency complementarity in DH–DPC. Columns correspond to DPC, DHM, and DH–DPC, respectively. Top row: reconstructed phase maps of the USAF target. Middle row: Fourier-spectrum magnitudes of the reconstructed phase maps. Bottom row: the combined DPC PTF magnitude for two orthogonal illumination axes, the DHM PTF magnitude, and their weighted combination defined in Eq. (13), illustrating complementary frequency coverage. Yellow curves show horizontal central profiles of the corresponding spectra and PTF magnitudes. Dashed circles mark the coherent and DPC spatial-frequency cutoffs.

## 3. Experimental setup

The DH-DPC system combines an off-axis holographic interferometer with programmable illumination, as shown in Fig. 2(a). A continuous-wave laser (532 nm, OBIS 532LS, Coherent) is split into object and reference arms. The object beam illuminates the specimen, and the transmitted light is collected by an objective lens (Plan N, 20×/0.4NA, Olympus) and imaged through a tube lens (AC254-200-A, Thorlabs). The object wave is combined with the tilted reference wave to record an off-axis hologram on a CMOS camera (pixel size: 2.4 μm, MIchrome 6, Tucsen). DPC illumination is generated by a programmable LED array (530 nm, WS2812B-93, BTF-lighting) programmed to produce half-annular illumination patterns. The outer illumination NA is matched to the objective NA, while the inner NA is set to $0.7\mathrm{NA}_{obj}$.

Three intensity images are acquired under half-annular LED illumination, using a complementary pair of patterns along one axis and a third pattern along the orthogonal axis, as shown in Fig. 2(b). The two images acquired under the complementary patterns are summed to produce an equivalent full-annular bright-field image. The missing complementary image along the orthogonal axis is then synthesized by subtracting the third acquired image from this bright-field image. The resulting two complementary pairs are used to calculate two orthogonal normalized differential images according to Eq. (5). Thus, each DH-DPC reconstruction requires four recorded frames: three LED illumination intensity images and one off-axis hologram. Figure 2(c) summarizes the subsequent phase reconstruction and complementary spectral fusion.

A USAF phase resolution target (nominal height: 50 nm; refractive index: 1.52; Benchmark Technologies) is imaged in air to evaluate the recovery of slowly varying phase distributions and fine structural details. Its nominal phase delay is 0.307 rad at the reference wavelength of 532 nm. The transition parameters in Eq. (11) are fixed at $u_0 = 0.11 f_0$ and $L = 0.12 f_0$ for all measurements, where $f_0 = \mathrm{NA}_{\mathrm{obj}} / \lambda_{\mathrm{DHM}}$.

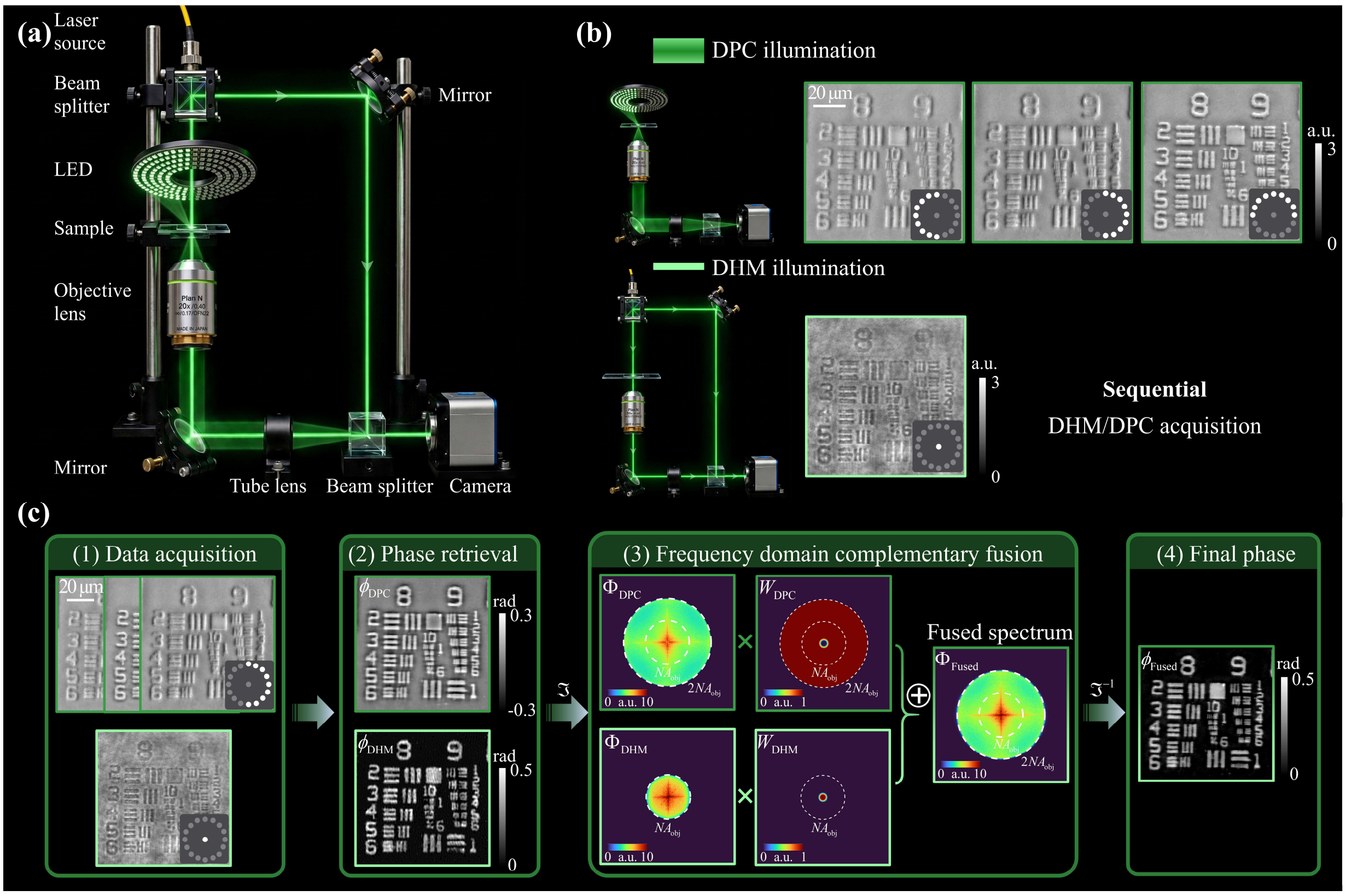

**Fig. 2.** Optical setup and reconstruction workflow of DH-DPC. (a) Optical configuration combining laser illumination for DHM and LED illumination for DPC. (b) Illumination configurations and corresponding raw data: three intensity images acquired under half-annular LED illumination and one off-axis hologram, recorded sequentially with the same camera. Insets show the corresponding illumination patterns. (c) Reconstruction workflow showing independent DHM and DPC phase recovery followed by complementary spectral fusion. The DHM and DPC phase spectra are weighted by complementary low-pass and high-pass functions, respectively, summed, and inverse Fourier transformed to obtain the fused phase map.

## 4. Experimental results

Figure 3(a) compares the phase maps of the USAF target reconstructed by DPC, DHM, and DH-DPC. DPC produces pronounced edge contrast but underestimates the phase within the large square feature. DHM recovers the phase plateau with visible fluctuations. DH-DPC recovers the square’s interior phase level while preserving the fine target structures. The enlarged regions in Fig. 3(b) further show that DPC and DH-DPC resolve the Element 4 of Group 10 (G10E4), corresponding to a line-pair period of 0.691 μm (1448 lp/mm), whereas DHM resolves G9E4, corresponding to 1.381 μm (724 lp/mm).

Figure 3(c1) shows the phase profiles across the square feature. The DPC profile remains below the nominal target phase over most of the interior, indicating inadequate recovery of slowly varying phase. The DH-DPC profile follows the nominal target phase more closely than DPC and exhibits smaller local fluctuations than DHM along the selected line. The fine-bar profiles in Fig. 3(c2) show distinguishable peaks corresponding to individual bars in DPC and DH-DPC, whereas these peaks are not fully separated in DHM. These results show that complementary fusion improves low-frequency phase recovery while preserving the fine-feature resolution of DPC.

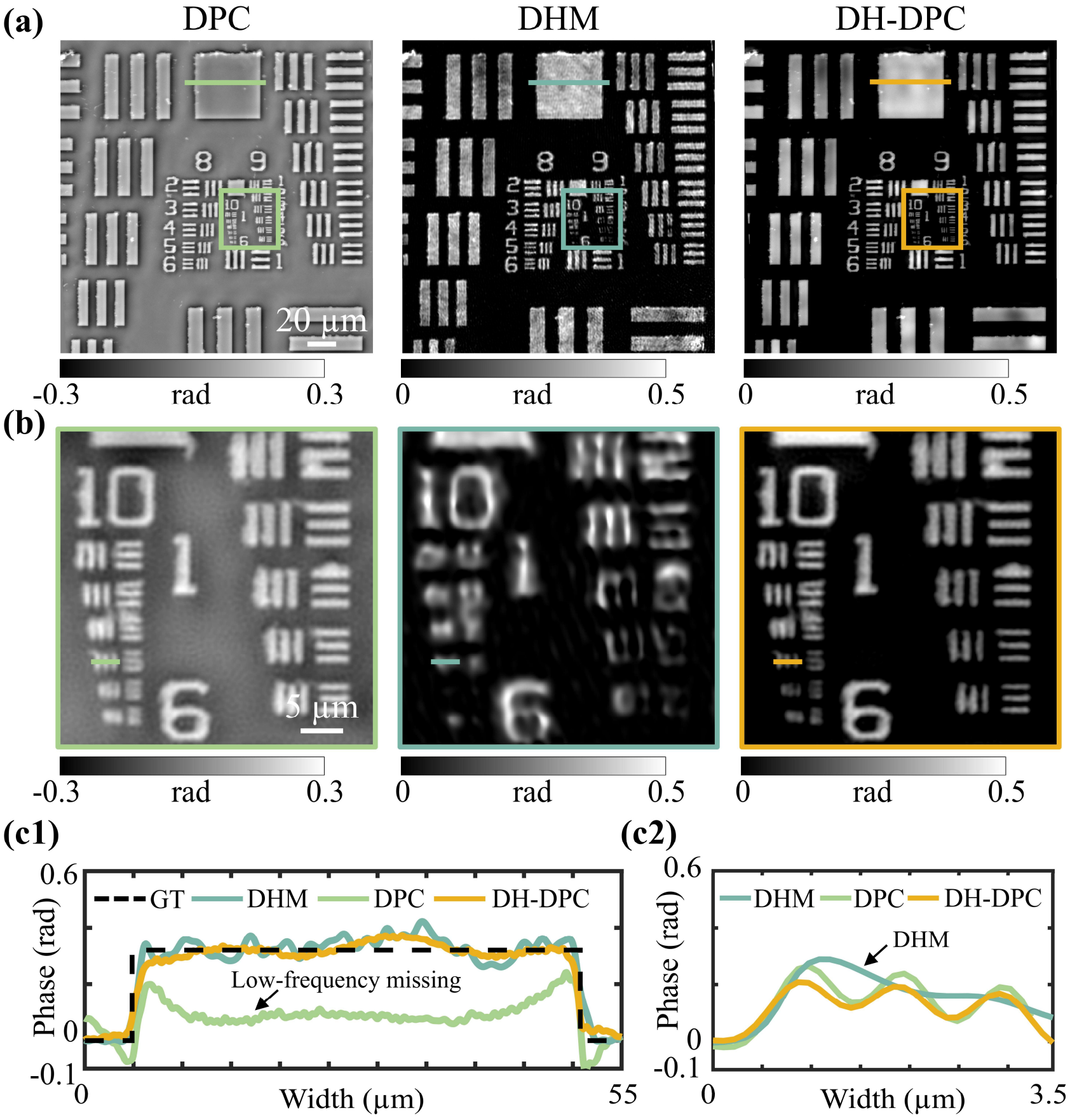

**Fig. 3.** Experimental results of the USAF phase target. (a) Phase maps reconstructed by DPC, DHM, and DH-DPC. (b) Enlarged views of the boxed regions in (a). (c1) Phase profiles across the large square feature along the marked lines in (a). (c2) Phase profiles across the fine bars along the marked lines in (b). The black dashed line in (c1) represents the nominal target phase.

To further evaluate the performance of DH-DPC on biological specimens, we imaged a Paramecium, with the reconstructed phase maps shown in Fig. 4(a). DPC provides clear contrast at the specimen boundaries and internal structures but underestimates the phase within the specimen. DHM recovers the overall phase distribution, although pronounced phase fluctuations are visible. DH-DPC preserves the overall morphology and internal structural details while reducing these fluctuations.

Figure 4(b) shows enlarged views of the solid-box regions in Fig. 4(a). The corresponding phase profiles reveal substantial phase underestimation in DPC. DHM recovers higher phase values but exhibits considerable local fluctuations, whereas DH-DPC retains the phase level recovered by DHM with reduced fluctuations. The enlarged views of the dashed-box regions in Fig. 4(c) further illustrate the differences in fine-structure recovery. The adjacent structures indicated by the white arrows are more clearly distinguished in DPC and DH-DPC than in DHM, as shown by their corresponding phase profiles.

The three-dimensional phase distributions in Fig. 4(d) further illustrate the differences among the three methods. DPC exhibits reduced phase contrast between the specimen interior and the surrounding background, whereas DHM recovers the overall phase distribution with pronounced local fluctuations. DH-DPC provides a smoother phase distribution while retaining the internal structural details.

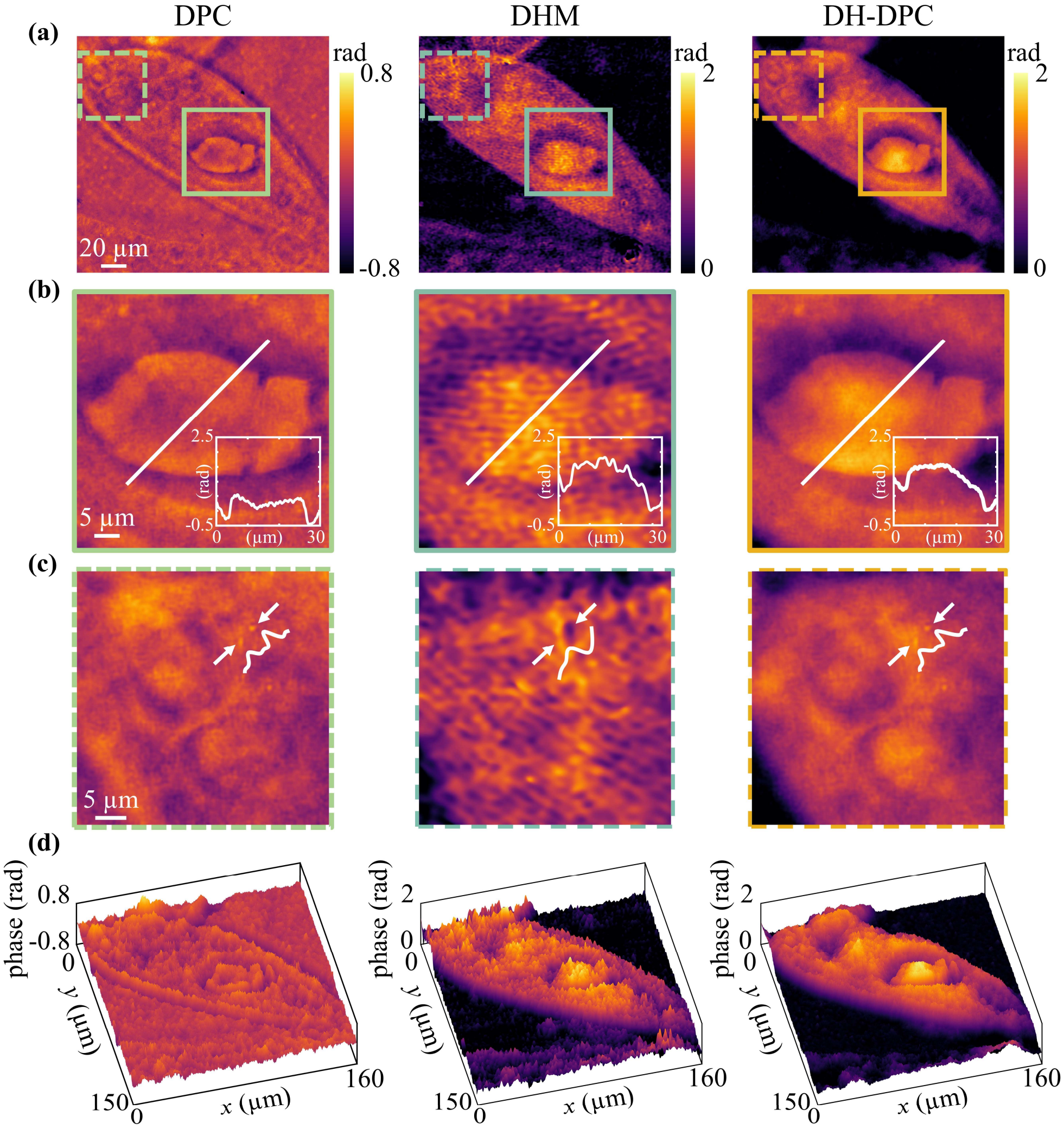

**Fig. 4.** Comparison of phase reconstructions of Paramecium using DPC, DHM, and DH-DPC. (a) Reconstructed phase maps. (b) Enlarged views of the solid-box regions in (a), with the corresponding phase profiles shown in the insets. (c) Enlarged views of the dashed-box regions in (a), with white arrows indicating selected fine structures and the corresponding phase profiles overlaid. (d) Three-dimensional representations of the reconstructed phase maps.

## 5. Discussion

DPC reconstructs phase by deconvolving differential intensity images with the corresponding PTFs. Although DPC provides a broader spatial-frequency bandwidth than DHM, its weak low-frequency PTF response makes phase recovery at low spatial frequencies sensitive to noise and regularization [11–13]. Consequently, DPC can resolve fine structures while substantially underestimating the phase within large structures. Extending the spatial-frequency bandwidth alone is therefore insufficient to ensure accurate phase reconstruction. In contrast, DHM retains low-frequency phase information, but its spatial resolution is limited by the coherent diffraction limit, and coherent imaging artifacts can introduce phase fluctuations. These characteristics motivate the combination of DHM and DPC for phase reconstruction.

In DH-DPC, the low-frequency phase components obtained from DHM compensate for the phase underestimation in DPC. Above the transition band, the reconstructed phase components are obtained entirely from DPC, preserving its spatial resolution while reducing the influence of high-frequency coherent imaging artifacts in DHM. The continuous spectral weighting provides a smooth transition between the two contributions. This explains the improved low-frequency phase recovery, reduced phase fluctuations, and preservation of fine structures observed in Figs. 3 and 4.

The contribution of DHM to low-frequency phase recovery becomes particularly important when the illumination NA is smaller than the objective NA. As described in Section 2.1, even with matched illumination, the weak low-frequency response of DPC limits the accurate recovery of slowly varying phase distributions. Under unmatched illumination, this limitation becomes more pronounced. According to the source–pupil overlap described by the DPC PTF [5], reducing the illumination NA below the objective NA introduces a central frequency region in which the PTF is zero. Phase information within this region cannot be recovered through regularized inversion of the DPC measurements. Since DHM retains phase information at these spatial frequencies, the complementary fusion provides a means of compensating for this loss.

To examine this effect experimentally, the outer illumination NA is reduced from $\mathrm{NA}_{\mathrm{obj}}$ to $0.95\mathrm{NA}_{\mathrm{obj}}$, while the inner illumination NA remains at $0.7\mathrm{NA}_{\mathrm{obj}}$. DPC under this condition is referred to as unmatched illumination DPC (uDPC), and its fusion with DHM is denoted DH-uDPC. As shown in Fig. 5, uDPC exhibits more pronounced phase underestimation and baseline distortion than matched DPC, although much of the fine target structure remains visible. DH-uDPC recovers the phase within the large target structures more accurately, producing a phase profile closer to the nominal target phase while preserving the fine structures resolved by uDPC. These results indicate that incorporating the holographic phase measurement reduces the dependence of DPC phase recovery on precise illumination matching.

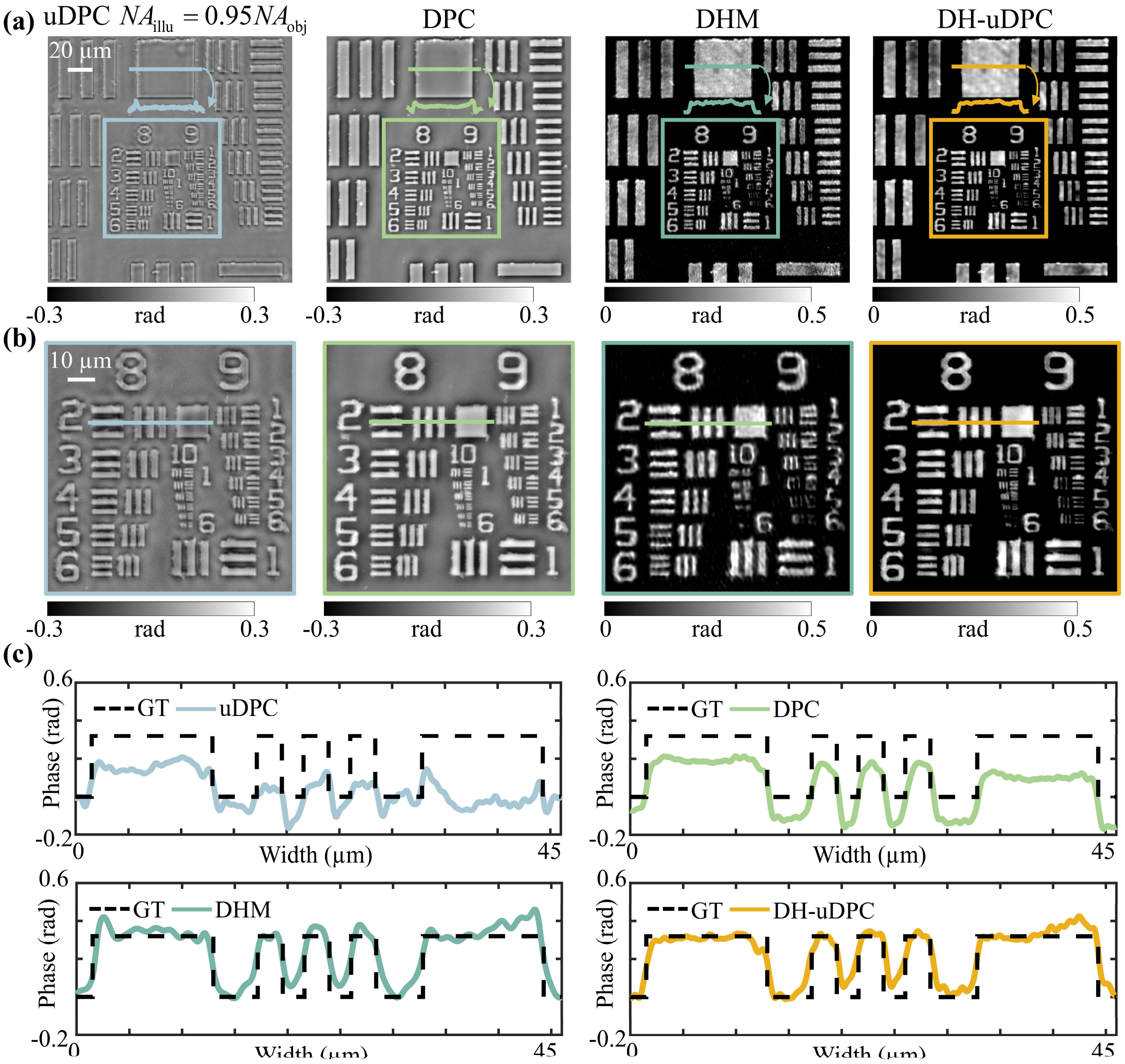

**Fig. 5.** Experimental phase recovery under unmatched illumination. a) Reconstructed phase maps of the USAF target obtained by uDPC, matched DPC, DHM, and DH–uDPC, with overlaid phase profiles across the large square feature. (b) Enlarged views of the boxed regions in (a). (c) Phase profiles along the marked lines in (b). The black dashed lines represent the nominal target phase.

Complementary phase measurements have also been employed in TIE-DPC, FPM-TIE, and holographic–ptychographic approaches to improve phase recovery across spatial frequencies [15,16,23,37]. In the proposed DH-DPC method, the complementary phase information is obtained from a single off-axis hologram and three intensity images acquired under asymmetric illumination. The DHM and DPC phase maps are reconstructed independently and subsequently combined through spectral weighting. This approach requires only four recorded frames and avoids iterative joint phase reconstruction, providing a straightforward implementation of complementary quantitative phase imaging.

The performance of DH-DPC depends on the quality of the individual phase reconstructions. Residual reference-wave errors in DHM may affect low-frequency phase accuracy, while noise and inaccuracies in the DPC forward model may affect the recovery of fine structures [32,38]. In the present study, the spectral weighting parameters are determined empirically. Adaptive weighting based on the frequency-dependent noise characteristics of the two measurements may further improve phase reconstruction. In addition, sequential acquisition limits the applicability of the current system to rapidly moving specimens. Combining DHM with single-exposure DPC schemes [39,40] could improve the temporal resolution for dynamic imaging. The weak-object approximation underlying DPC also limits its applicability to specimens with large phase variations or strong scattering [41]. Extending the method to thick specimens would require a more comprehensive three-dimensional imaging model [42].

## 6. Conclusion

In this work, we present digital holography-assisted differential phase contrast (DH-DPC) microscopy for quantitative phase imaging by exploiting the complementary spatial-frequency responses of DHM and DPC. The proposed method compensates for the weak low-frequency response of DPC while preserving its high spatial resolution and reducing the phase fluctuations observed in DHM. Experiments on a USAF phase target show that DH-DPC recovers the phase delay within the large square feature more accurately than DPC and exhibits smaller local phase fluctuations than DHM. Both DH-DPC and DPC resolve a line-pair period of 0.691 μm, compared with 1.381 μm for DHM alone. For a Paramecium specimen, DH-DPC retains the overall phase distribution measured by DHM while resolving the fine internal structures visible in DPC. Furthermore, the recovery of low-frequency phase information under unmatched illumination demonstrates that DH-DPC reduces the dependence of quantitative phase reconstruction on precise illumination matching. Requiring only one off-axis hologram and three intensity images acquired under asymmetric illumination, DH-DPC enables high-resolution quantitative phase imaging without axial scanning or iterative joint reconstruction.

## Funding

Jiangsu Provincial Basic Research Special Fund (Major Innovation Platform Program); Jiangsu Provincial Funds for Distinguished Young Scholars (BK20240023); National Natural Science Foundation of China (62375280); National Key Research and Development Program of China (2024YFC2417400); Research Start-up Fund for High-level Talents of Huaiyin Normal University.

## CRediT authorship contribution statement

**Hu Liu:** Conceptualization; Methodology; Formal analysis; Investigation; Writing – original draft; Writing – review & editing. **Jialin Liu:** Methodology; Formal analysis; Investigation; Writing – review & editing. **Wei Zhou:** Methodology; Writing – review & editing. **Linbo Wang:** Methodology; Writing – review & editing. **Yao Tan:** Methodology; Writing – review & editing. **Xibin Yang:** Funding acquisition; Resources; Supervision; Conceptualization; Methodology; Formal analysis; Writing – review & editing.

## Declaration of competing interest

The authors have no conflicts of interest to declare.

## Data availability

Data will be made available on request